\documentclass[letterpaper]{article} % DO NOT CHANGE THIS
\usepackage{aaai2027}  % DO NOT CHANGE THIS
\usepackage[hyphens]{url}  % DO NOT CHANGE THIS
\usepackage{graphicx} % DO NOT CHANGE THIS
\usepackage{natbib}  % DO NOT CHANGE THIS AND DO NOT ADD ANY OPTIONS TO IT
\usepackage{caption} % DO NOT CHANGE THIS AND DO NOT ADD ANY OPTIONS TO IT
\usepackage{algorithm}
\usepackage{algorithmic}

\usepackage{amsfonts}
\usepackage{bm}
\usepackage{amsmath}
\usepackage{newfloat}
\usepackage{listings}
\DeclareCaptionStyle{ruled}{labelfont=normalfont,labelsep=colon,strut=off} % DO NOT CHANGE THIS
\floatstyle{ruled}
\newfloat{listing}{tb}{lst}{}
\floatname{listing}{Listing}

\usepackage{booktabs}

\title{From Trajectories to Skills: Temporal Skill Reuse for Efficient Exploration \\in Cooperative MARL}
\author {
    Kangze He\textsuperscript{\rm 1,6,7}\equalcontrib,
    Yuanjun Li\textsuperscript{\rm 1,6,7}\equalcontrib, 
    Zhihao Chen\textsuperscript{\rm 1}, 
    Mingchao Zhang\textsuperscript{\rm 1,6,7}, 
    Kun Hu\textsuperscript{\rm 5}, \\
    Dapeng Li\textsuperscript{\rm 3, 4}, 
    Lingming Zeng\textsuperscript{\rm 3}, 
    Bin Zhang\textsuperscript{\rm 2}, 
    Zhiwei Xu\textsuperscript{\rm 1,6,7}\corresponding, 
    Zhumin Chen\textsuperscript{\rm 1,6,7}
}
\affiliations {
    \textsuperscript{\rm 1}Shandong University
    \textsuperscript{\rm 2}%Institute of Automation, Chinese Academy of Sciences\\
    The Key Laboratory of Cognition and Decision Intelligence for Complex Systems, \\Institute of Automation, Chinese Academy of Sciences
    \textsuperscript{\rm 3}Li Auto Inc.
    \textsuperscript{\rm 4}Tsinghua University\\
    \textsuperscript{\rm 5}College of Computer Science and Technology, National University of Defense Technology\\
    \textsuperscript{\rm 6}Shandong Provincial Key Laboratory of Computing-Network Integration, Shandong University \\
    \textsuperscript{\rm 7}Qingdao Key Laboratory of Trustworthy Artificial Intelligence, Shandong University
    \\hekangze@mail.sdu.edu.cn, liyuanjun@mail.sdu.edu.cn, zhiwei\_xu@sdu.edu.cn
}
\begin{document}

\maketitle

\begin{abstract}
Effective coordination in cooperative multi-agent reinforcement learning (MARL) often depends on temporally extended behaviors, yet conventional exploration operates at single-step joint actions and fails to explicitly reuse valuable multi-step sequences.
In this paper, we propose \textbf{T}emporal \textbf{S}kill \textbf{R}euse (\textbf{TSR}), a training-time framework that dynamically extracts high-value joint-action fragments from online trajectories and reuses them as temporal skills to guide exploration. 
Unlike hierarchical methods, TSR introduces no separate high-level policy and preserves decentralized execution. 
Specifically, TSR trains an auxiliary multi-particle state-value network with a maximum mean discrepancy (MMD) objective to evaluate candidate fragments via a position-aware optimistic scoring heuristic, retaining the top-scoring fragments in a compact skill library.
During training, stored skills are retrieved through relative state-feature similarity and fragment quality, and initiated according to an interest-weighted reuse probability that gradually anneals over training. 
TSR therefore provides temporary exploration guidance while leaving the backbone learner and evaluation policy unchanged.
Experiments on multiple MARL scenarios show that TSR-enhanced algorithms improve sample efficiency and achieve competitive or superior performance against strong baselines.

\end{abstract}


\section{Introduction}
Effective cooperation in multi-agent reinforcement learning often depends on sequences of joint actions, as in coordinated navigation and formation adjustment~\cite{lowe2017multi,amato2024introduction, xu2025reidentify}. 
However, exploration in most MARL algorithms is still conducted at the level of individual time steps. 
When a useful coordination pattern is encountered during online interaction, it is absorbed only indirectly through subsequent parameter updates and is not explicitly preserved as a reusable behavioral unit. 
Consequently, agents may need to rediscover the same short but valuable joint-action sequences across episodes. 
This repeated discovery reduces exploration efficiency, particularly in tasks requiring sustained coordination or delayed feedback.\looseness=-1

\begin{figure}[t]
\centering
\includegraphics[width=0.9\columnwidth]{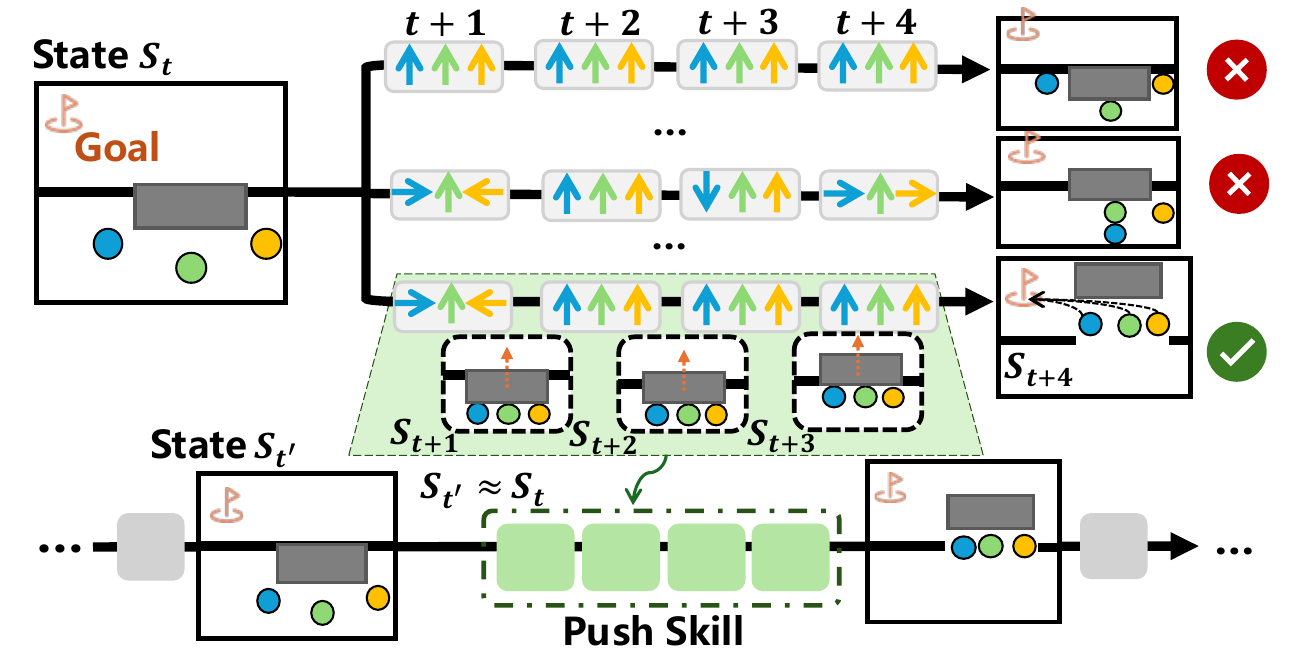}
\caption{Illustration of temporal skill reuse. Agents jointly push an obstacle to clear a passage. The successful joint-action sequence is stored as a \emph{push skill} and may guide later exploration from a similar state $s_{t'} \approx s_t$.\looseness=-1}
\label{fig:introduction}
\vspace{-5mm}
\end{figure}

High-value coordination patterns may nevertheless emerge naturally in online trajectories as short joint-action fragments. 
Figure~\ref{fig:introduction} illustrates this motivation through a cooperative navigation task in which multiple agents must jointly push an obstacle blocking the path to the goal.
Because the obstacle moves only under coordinated pushes, different joint-action sequences starting from the same state can lead to markedly different outcomes. 
The fragment highlighted in green enables the agents to push the obstacle away from the passage and open a route toward the goal. 
Its effectiveness does not come from any individual action alone, but from the temporal composition of coordinated actions over multiple consecutive steps. 
Once discovered during online exploration, such a fragment could be retained and later reused in a compatible situation to guide subsequent exploration~\cite{cetin2021learning,yunis2024subwords}. 
This observation motivates treating valuable joint-action fragments as reusable temporal skills.\looseness=-1
%%%%%%%%%%%%%%%%%%%%%%%%%%%%
%%%%%%%%%%%%%%%%%%%%%%%%%%%%%%%

Temporal abstraction has been widely studied in single-agent reinforcement learning, where primitive actions are organized into temporally extended behaviors such as options, routines, and action-sequence skills to improve exploration and learning efficiency~\cite{sutton1999between,machado2023temporal,cetin2021learning,yunis2024subwords}. 
Recent MARL studies have extended skill learning to cooperative settings, aiming to capture reusable coordination patterns that operate over multiple time steps and generalize across tasks~\cite{liu2022heterogeneous,yang2023hierarchical, hu2026code, zhang2023discovering,chen2024variational,liu2025learning}.
These methods underscore the importance of temporally extended coordination, but typically rely on additional mechanisms for skill representation and execution.
In contrast, useful coordination fragments may already be present in trajectories collected during standard online training. This raises the possibility of reusing them directly, rather than introducing a separate hierarchical skill-learning framework.\looseness=-1

Directly reusing joint-action fragments, however, involves several challenges.
(i) Historical trajectories contain both useful and redundant segments, and fragments drawn from successful episodes do not necessarily contribute to meaningful progress. 
Reusable fragments should therefore be identified according to the local improvement they induce, rather than solely by the final return of their source trajectories~\cite{oh2018self,jeon2022maser,xupeak}. 
(ii) The effectiveness of a temporal abstraction depends on its initiation state, as an action sequence extracted from one situation may become ineffective or even harmful in a substantially different state~\cite{khetarpal2020options}. 
(iii) Reuse must preserve decentralized execution in MARL: even when joint fragments are selected centrally during training, they should act solely as temporary exploration guidance for off-policy learners rather than introducing a centralized test-time controller.
Effective joint-fragment reuse therefore requires selecting valuable fragments, retrieving them in compatible states, and using them only as temporary training-time guidance while preserving decentralized evaluation.\looseness=-1

To address these challenges, we propose \textbf{T}emporal \textbf{S}kill \textbf{R}euse (\textbf{TSR}), a training-time framework that discovers and reuses high-value joint-action fragments from online experience. 
TSR trains an auxiliary multi-particle state-value network with a maximum mean discrepancy (MMD) objective and ranks candidate fragments using a position-aware optimistic scoring heuristic~\cite{nguyen2021distributional,xupeak}.
High-scoring fragments are then retained in a compact skill library, while the learned representation is used to match the current state with compatible skill initiation states. 
During training, the best-matched skill is triggered with an interest-weighted probability that gradually decays over time. 
Once triggered, all agents synchronously execute the stored joint-action sequence, with unavailable actions handled by the underlying policy. 
TSR is disabled during evaluation and leaves the optimization and decentralized execution of the underlying MARL algorithm unchanged.\looseness=-1

To summarize, the main contributions are as follows:
\begin{itemize}
\item A new perspective on temporal abstraction in MARL is investigated by directly reusing high-value joint-action fragments emerging from online experience, without learning a separate skill space or hierarchical controller.

\item \emph{Temporal Skill Reuse} (TSR) is proposed to construct a skill library from replayed trajectories, identify valuable fragments through position-aware optimistic scoring, and reuses skills using learned state value representation.

\item TSR provides temporary skill-based guidance during training. Experiments across cooperative multi-agent benchmarks demonstrate its effectiveness while preserving fully decentralized execution during evaluation.
\end{itemize}

\section{Related Work}
\subsection{Temporal Abstraction in Reinforcement Learning}

Temporal abstraction aims to improve exploration and long-horizon decision-making by organizing primitive actions into reusable multi-step behaviors. 
The options framework formalizes temporally extended actions through state-dependent initiation, intra-option execution, and termination~\cite{sutton1999between}. 
Subsequent studies have instantiated action-sequence abstraction in different forms. 
Learning Routines constructs variable-length action routines~\cite{cetin2021learning}, while RAPL extracts reusable routines from a single demonstration~\cite{zhao2021augmenting}. 
SaS instead represents recurrent action subsequences as reusable skill tokens~\cite{yunis2024subwords}.
Because the effectiveness of a temporal abstraction depends on the current state, prior work has also studied state-dependent initiation through interest functions~\cite{khetarpal2020options} and uncertainty estimates that suppress unreliable extended actions~\cite{lee2024learning}. 
Together, these studies establish the importance of state-dependent temporal action reuse, but typically require dedicated mechanisms to construct or learn temporal abstractions. 
In contrast, our proposed TSR directly retains concrete joint-action fragments discovered in online trajectories and reuses them solely to guide training-time exploration.\looseness=-1

\subsection{Experience-Guided Exploration in MARL}
Skill learning has been extended to cooperative MARL to capture coordination over longer temporal horizons. 
Representative methods learn reusable behaviors at the agent or team level and seek coordination patterns that generalize across tasks and datasets~\cite{liu2022heterogeneous,yang2023hierarchical,zhang2023discovering,hu2026agta, liu2025learning,chen2024variational}.
A related line of work reuses past experience to improve exploration efficiency. 
Existing methods derive subgoals from replay buffers, prioritize novel experience during learning, or generate intermediate guidance for sparse-reward tasks~\cite{li2026qsim,jeon2022maser,chen2025novelty,li2025qllm,li2024generative}. 
%TSR differs from both directions by directly selecting concrete joint-action fragments from online trajectories and retrieving them in compatible states. 
%These fragments provide temporary training-time guidance through a gradually decaying reuse probability, while decentralized execution remains unchanged during evaluation.
TSR directly stores joint-action fragments from online trajectories and retrieves them to guide exploration during training. The backbone policy acts directly during decentralized evaluation.\looseness=-1

%%%%%%%%%%%%%%%%%%%%%%%%%%%%%%%%%%%%%%%%%%%%%%%%%%%%
\section{Background}
\subsection{Off-Policy Value Decomposition}
Off-policy value decomposition enables cooperative agents to learn decentralized policies from trajectories collected during previous exploration. 
Each agent $a\in\{1,\ldots,n\}$ estimates an individual utility $Q_a(\tau^a,u^a)$ from its local action-observation history $\tau^a$ and action $u^a$. 
Value-decomposition methods then construct a centralized joint action-value function $Q_{\mathrm{tot}}$ from these individual utilities, while preserving decentralized action choices.
QMIX~\cite{qmix} uses a state-conditioned mixing network:
\begin{equation}
\resizebox{0.89\columnwidth}{!}{%
$\displaystyle
Q_{\mathrm{tot}}(\boldsymbol{\tau},\mathbf{u},s)=f_{\mathrm{mix}}\left(Q_1(\tau^1,u^1),\ldots,Q_n(\tau^n,u^n);s\right),$%
}
\end{equation}
%where $\boldsymbol{\tau}=(\tau^1,\ldots,\tau^n)$ and $\mathbf{u}=(u^1,\ldots,u^n)$ denote the joint history and joint action, respectively. The global state $s$ is available only during centralized training, and $f_{\mathrm{mix}}$ combines the individual utilities into $Q_{\mathrm{tot}}$.
%The monotonicity constraint ensures that independently maximizing each $Q_a$ also maximizes the joint action value, thereby enabling decentralized greedy execution.
%During training, episodes generated by exploratory behavior policies are stored in a replay buffer $\mathcal{D}$.
%Because these historical policies may differ from the current greedy policy, learning from replayed trajectories is off-policy. 
where $\boldsymbol{\tau}=(\tau^1,\ldots,\tau^n)$ and $\mathbf{u}=(u^1,\ldots,u^n)$ are the joint history and joint action, $s$ is the global state available only during training, and $f_{\mathrm{mix}}$ enforces monotonicity so that decentralized greedy action selection over each $Q_a$ maximizes $Q_{\mathrm{tot}}$.
Exploratory episodes are stored in a replay buffer $\mathcal{D}$ for off-policy training.
For transitions sampled from $\mathcal{D}$, QMIX minimizes the TD-error loss:
%For a transition sampled from $\mathcal{D}$, QMIX minimizes the TD-error loss over episodes sampled :
\begin{equation}
\label{eq:td_loss}
\resizebox{0.89\columnwidth}{!}{%
$\displaystyle
\mathcal{L}(\theta) = \mathbb{E} \left[ \left( r + \gamma \max_{\bm{u'}} Q_{\text{tar}}(\bm{\tau'}, \bm{u'}; \theta^-) - Q_{\text{tot}}(\bm{\tau}, \bm{u}; \theta) \right)^2 \right],$%
}
\end{equation}
%where $r_t$ is the shared reward,  $\theta$ denotes the online network parameters. $(Q_{\text{tot}}(\bm{\tau}, \bm{u}; \theta)$ denotes the value produced by the main network, and the target value $Q_{\text{tar}}(\bm{\tau'}, \bm{u'}; \theta^-)$ is generated by a target network with frozen parameters $\theta^-$. The target parameters are periodically updated from the main network to improve training stability~\cite{DQN}.
where $r$ is the shared reward, $\gamma$ is the discount factor, and $\theta$ and $\theta^-$ denote the parameters of the online network $Q_{\text{tot}}$ and the periodically updated target network $Q_{\text{tar}}$~\cite{DQN}.
This approach allows for the use of historical trajectories to assist in current value learning while maintaining centralized training with decentralized execution (CTDE)~\cite{lowe2017multi} architecture. Therefore, this TSR adopts QMIX as the default underlying architecture.

\subsection{Option and Macro-Action Framework}
Temporal abstraction represents a sequence of primitive decisions as a temporally extended behavioral unit, reducing the need to reconsider each action independently at every
environment step. The options framework~\cite{sutton1999between}  formalizes such behaviors as
\begin{equation}
o=\langle \mathcal{I}_o,\pi_o,\beta_o\rangle,
\end{equation}
%where $\mathcal{I}_{o}$ is the set of states in which option $o$ can be initiated. $\pi_{o}$ represents its intra-option policy, and $\beta_{o}$ specifies the probability of termination.
%Once initiated, an option follows $\pi_o$ until it terminates according to $\beta_o$. This formulation highlights three general properties of a temporal skill: state-dependent initiation, multi-step execution, and termination.
where $\mathcal{I}_{o}$ is the initiation state set, $\pi_{o}$ is the intra-option policy executed until termination, and $\beta_{o}$ specifies the termination probability. This formulation captures three key properties of a temporal skill: state-dependent initiation, multi-step execution, and termination.

The same principle extends to cooperative multi-agent settings through macro-actions. In a MacDec-POMDP~\cite{amato2019modeling}, each agent $a$ has a finite macro-action set $\mathcal{A}^{a}_{mac}$, and the corresponding joint macro-action space is defined as 
\begin{equation}
\mathcal{A}_{mac}=\mathop{\times}_{a=1}^{n}\mathcal{A}^{a}_{mac}.
\end{equation}
%Each local macro-action is modeled as an option whose execution depends only on information available to the corresponding agent. Since the durations of different macro-actions vary, their termination times do not need to be synchronized. 
Each local macro-action operates as an option conditioned solely on agent $a$'s local information and may terminate asynchronously due to varying durations.
Overall, options provide a general, state-based model for behavior spanning time, while explicit action sequences and multi-agent macro-actions apply this concept at increasingly specific and collaborative levels.
%%%%%%%%%%%%%%%%%%%%%%%%%%%%%%%%%%%%%%%%%%%%%%%%%%%%%%%
\begin{figure*}[t]
\centering
\includegraphics[width=0.9\textwidth]{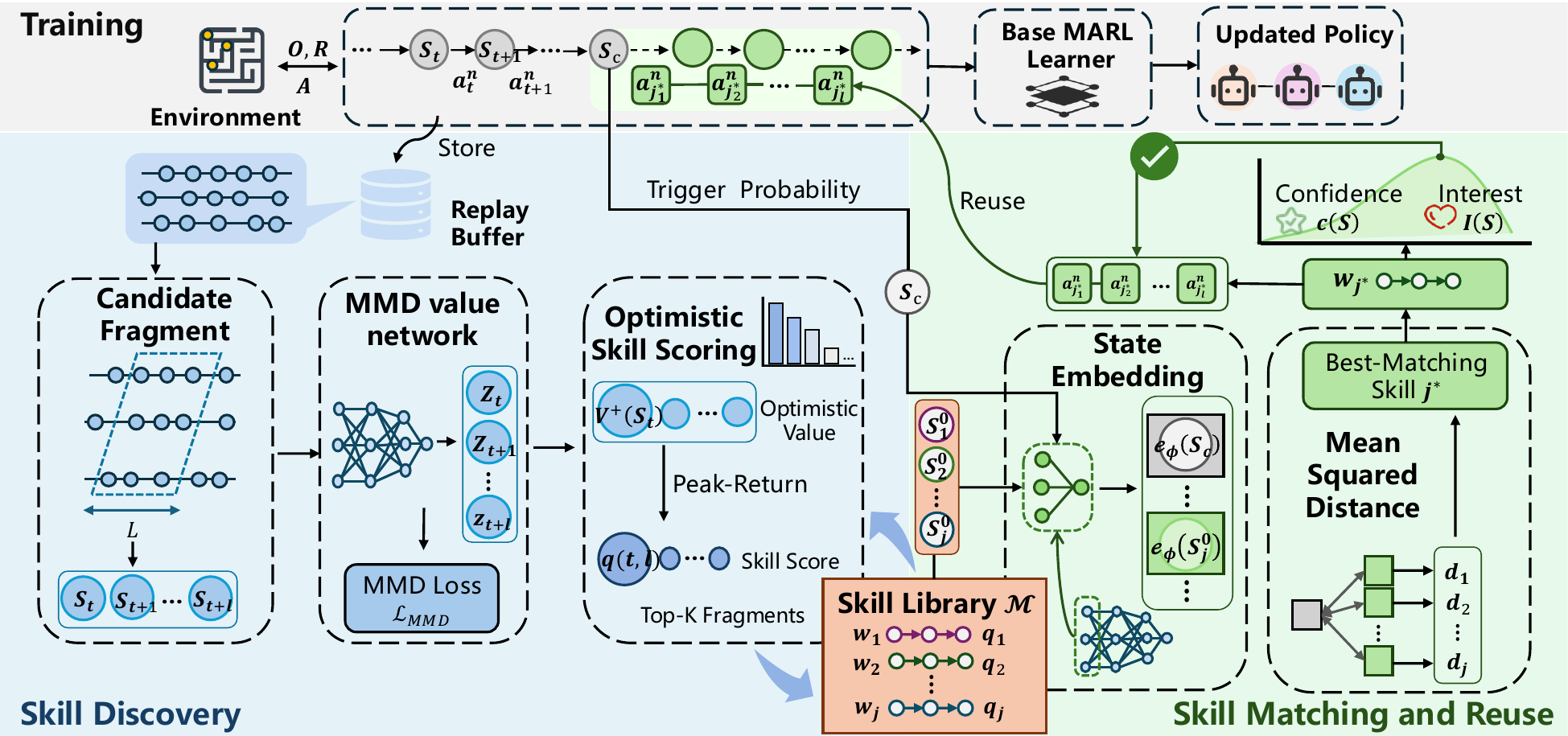}
\caption{Overview of Temporal Skill Reuse. TSR first discovers high-value temporal skills from replayed episodes by scoring candidate joint-action sequences with an optimistic MMD value network. During training, the current global state is embedded by the hidden layer of the same value network and softly matched to stored skill initiation states. A matched skill is reused with an annealed and interest-weighted probability; unavailable skill actions fall back to the base policy action.}
\vspace{-4mm}
\label{fig:tsr-overview}
\end{figure*}
%%%%%%%%%%%%%%%%%%%%%%%%%%%%%%%%%%%%%%%%%%%%%%%%%%%%%
\section{Method}
To improve exploration in cooperative MARL, we propose \emph{Temporal Skill Reuse} (TSR), a training-time framework that augments value-decomposition MARL with reusable temporal skills. TSR preserves the original learner and decentralized execution.
TSR extracts high-value joint-action fragments as temporal skills and stores them in a skill library. During training, the current state is matched with stored skills using a value-based state embedding
and reuses the selected fragment with an annealed, confidence-aware probability. 
%This design directly reuses valuable coordination patterns discovered from online experience without requiring additional hierarchical structures or external supervision.
%TSR reuses coordination patterns from online experience without an added hierarchy or external supervision.

\subsection{Multi-Agent Temporal Skill Discovery}
In single-agent reinforcement learning, temporal skills can be represented as ordered sequences of primitive actions~\cite{cetin2021learning}. TSR extends this abstraction to MARL as a sequence of joint actions, preserving the behavior of all agents across multiple steps and thereby representing a reusable coordination pattern extracted from multi-agent experience.
Specifically, a skill is represented as
\begin{equation}
    \omega_j=\left(s_j^0,\mathbf{w}_j^{0:L-1},s_j^L,q_j\right),
\end{equation}
where \(s_j^0\) and \(s_j^L\) denote the initial and terminal global states, \(\mathbf{w}_j^{0:L-1}\) represents a length-\(L\) sequence of joint actions, and \(q_j\) denotes the skill score.
The joint-action sequence contains the individual actions of all agents and allows TSR to capture coordinated behaviors that cannot be represented by independent single-agent actions.

To evaluate the quality of joint-action fragments, TSR learns an auxiliary MMD-trained state-value network $Z_\phi$.
%Given a global state $s$, the network predicts a return distribution with $M$particles:
%The network is trained using an MMD-based distributional regression objective~\cite{nguyen2021distributional}.
%For each sampled transition $(s_t,r_t,s_{t+1})$, the target particles can be obtained from the current reward and the next-state return predicted by the target network:
For each global state $s$, it produces $M$ scalar outputs $Z_\phi(s)=\{z_\phi^m(s)\}_{m=1}^{M}.$
For each sampled transition $(s_t,r_t,s_{t+1},d_t)$, the target particles can be obtained from the current reward and the next-state return predicted by the target network:\looseness=-1
\begin{equation}
    y_t^m=r_t+\gamma(1-d_t)z_{\bar{\phi}}^m(s_{t+1}),
    \quad m=1,\ldots,M,
\end{equation}
%where $d_t$ denotes the terminal indicator and $\bar{\phi}$ represents the parameters of the target network.
where $d_t$ indicates termination, and the target parameters $\bar{\phi}$ are held fixed during each update.
With $x_i=z_\phi^i(s_t)$ and $y_i=y_t^i$, we average the following maximum mean discrepancy (MMD) loss over valid replay transitions~\cite{nguyen2021distributional}:\looseness=-1
\begin{equation}
\mathcal{L}
=\frac{1}{M^2}\sum\nolimits_{i,j=1}^{M}
\bigl[k(x_i,x_j)+k(y_i,y_j)-2k(x_i,y_j)\bigr].
\end{equation}
Here, we use $k(a,b)=-|a-b|^\alpha$ with $\alpha=2$. The sum includes diagonal terms and reduces to $2(\bar{x}-\bar{y})^2$, where $\bar{x}$ and $\bar{y}$ are the respective output means. 
The predicted and target particle distributions are matched by the MMD objective.

The learned value distribution is used to make optimistic estimates of future returns.
Specifically, the optimistic state value is computed by averaging the largest $N$ return particles:\looseness=-1
\begin{equation}
    V^+(s_t)=\frac{1}{N}
    \sum\nolimits_{m=M-N+1}^{M}z_\phi^{(m)}(s_t),
\end{equation}
where $z_\phi^{(1)}(s_t)\leq\cdots\leq z_\phi^{(M)}(s_t)$.
For each MARL trajectory, the optimistic peak-return curve is defined as:\looseness=-1
\begin{equation}
    R^+(t)=\sum\nolimits_{i=0}^{t-1}\gamma^i r_i+V^+(s_t).
\end{equation}
The quality of a length $L$ joint-action fragment beginning at time step $t$ is then measured by the increase in this optimistic return from its initial state to its terminal state:\looseness=-1
\begin{equation}
    q(t,L)=R^+(t+L)-R^+(t).
\label{eq:skill-score}
\end{equation}
This increase captures both the rewards accumulated during the fragment and the change in optimistic value between its initial and terminal states.
Because terminal rewards often appear only near episode ends after earlier coordination has already established decisive advantages.  We intentionally leave $V^+(\cdot)$ undiscounted while discounting rewards by $\gamma^i$ in Eq.~\eqref{eq:skill-score} to curb late-reward dominance and highlight early-to-mid-stage value gains $V^+(s_{t+L})-V^+(s_t)$.
Otherwise identical fragments can therefore score differently at different
episode positions.
At each refresh, TSR updates the scores and retains the top-$K$ candidates in $\mathcal{M}$.

\begin{figure}[h]
\centering
\includegraphics[width=\columnwidth]{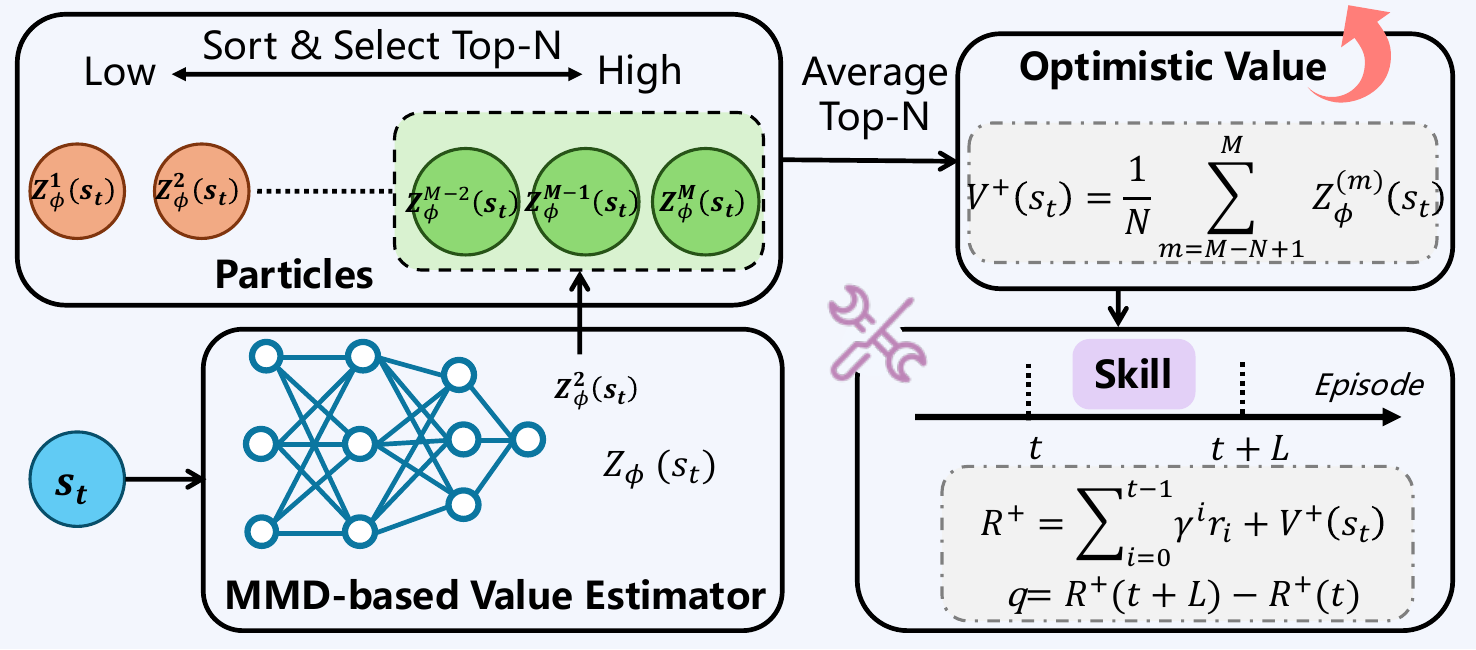}
\caption{MMD value network used by TSR. The network predicts return particles for optimistic skill scoring. Its first hidden layer after ReLU is reused as the state embedding for skill matching.}
\vspace{-5mm}
\label{fig:mmd-value-embedding}
\end{figure}
\begin{figure*}[t]
\centering
\includegraphics[width=\textwidth]{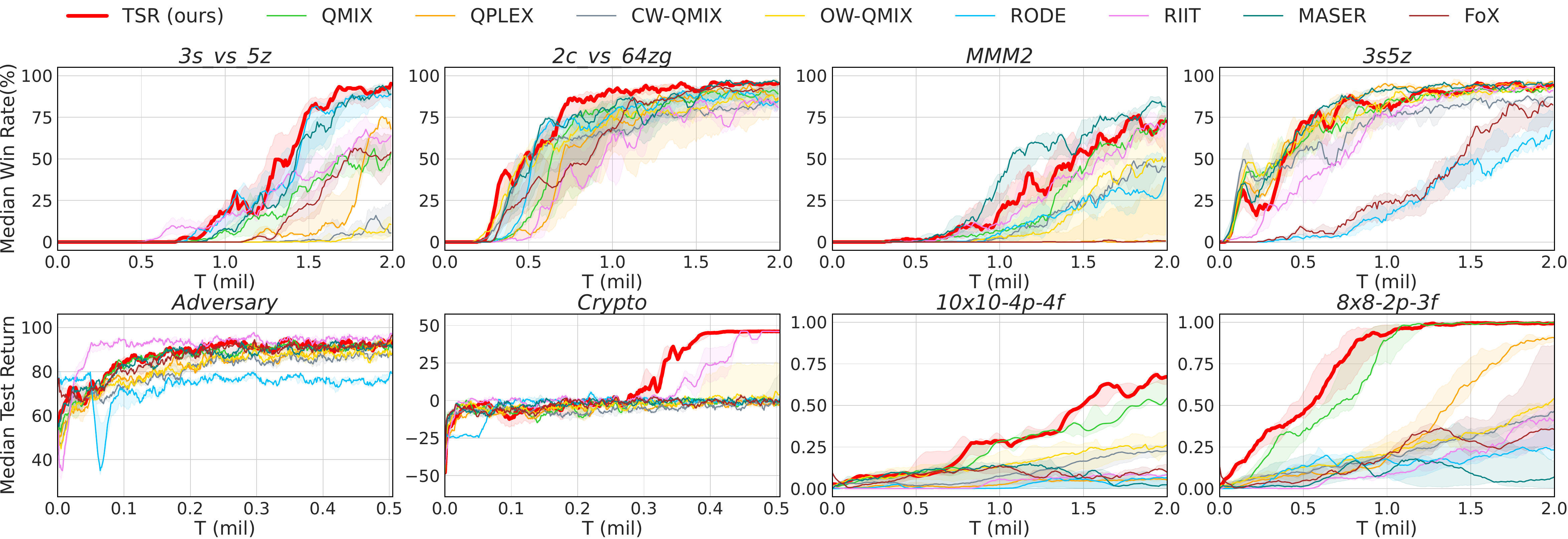}
\vspace{-3mm}
\caption{Main comparison on SMAC, MPE, and LBF. Solid curves show the median performance and shaded regions indicate interquartile ranges.
}
\vspace{-3mm}
\label{fig:main_results}
\end{figure*}

\subsection{State-Embedding Skill Matching}
A stored skill is useful only when its initiation state is compatible with the current state. 
To retrieve such skills, TSR uses the hidden feature of the MMD value network to measure state similarity. 
Specifically, the output of the first hidden layer of $Z_\phi$ is adopted as the state embedding $e_\phi(s)$. 
This embedding evolves with the value network during training, providing a value-aware metric for skill retrieval. 
For each stored skill $\omega_j$ with initiation state $s_j^0$, TSR measures its compatibility with the current state $s$ by
\begin{equation}
    d_j(s)=\frac{1}{D}\left\|e_\phi(s)-e_\phi(s_j^0)\right\|_2^2,
\label{eq:skill-distance}
\end{equation}
where $D$ is the embedding dimension. 
A smaller distance indicates greater compatibility between the current state and the state from which the skill was extracted. 
However, state compatibility alone is insufficient for reliable retrieval. Multiple skills may have similar initiation states but differ substantially in quality, while the nearest skill may still be a poor candidate if the current state is dissimilar to all stored initiation states. TSR therefore first combines state compatibility with the skill score obtained during skill discovery to determine which skill should be selected.
To make the two quantities comparable, the distances and scores are normalized as
$\hat d_j(s)=d_j(s)/\mathrm{median}_{i}(d_i(s))$ and
$\hat q_j=(q_j-\mu_q)/\sigma_q$, respectively,
where $\mu_q$ and $\sigma_q$ are the mean and standard deviation of the skill scores in $\mathcal{M}$.
The retrieval preference is\looseness=-1 %then defined as
\begin{equation}
\ell_j(s)=-\hat{d}_j(s)+\lambda\hat{q}_j,
\end{equation}
where $\lambda$ controls the contribution of skill quality. These preferences are converted into a distribution over the skill library:
\begin{equation}
    \pi_j(s)=\frac{\exp[\ell_j(s)]}
    {\sum_{\omega_i\in\mathcal{M}}\exp[\ell_i(s)]}.
\label{eq:match-softmax}
\end{equation}
When candidate skills have similar state compatibility, TSR selects the most preferred one as
$j^*=\arg\max_j\pi_j(s).$
Although this procedure always returns a best-matching skill, the match may be unreliable when the distribution is nearly uniform.
Directly reusing such an uncertain match may introduce inappropriate joint actions.
TSR therefore measures the confidence $c$ of the retrieval result by comparing the probability of the selected skill with the uniform baseline:
\begin{equation}
c(s)=\frac{\pi_{j^*}(s)-1/|\mathcal{M}|}{1-1/|\mathcal{M}|},
\end{equation}
which approaches $1$ when a single skill is clearly preferred and $0$ when no candidate stands out. 
Rather than changing which skill is selected, this confidence controls how strongly the retrieved skill should influence data collection.
Subsequently, this confidence level is mapped to an interest factor:
\begin{equation}
I(s)=\eta+(1-\eta)c(s),
\end{equation}
where $\eta$ is the minimum interest level. In the following reuse stage, $I(s)$ scales the annealed base reuse probability, making confident matches more likely to be executed while suppressing uncertain reuse.

\subsection{Training-Time Skill Reuse}
TSR intervenes only in training-time data collection and is disabled during evaluation, where agents directly follow the learned decentralized policies. 
To avoid storing unreliable behaviors collected at the beginning of training, TSR is activated only after the epsilon-greedy exploration schedule has annealed. 
Thereafter, whenever no skill is active, TSR retrieves the best-matched skill $j^*$ according to Eq.~\eqref{eq:match-softmax} and determines whether to initiate it by combining training progress with the state-dependent interest factor.
The base reuse probability decays linearly over training:
\begin{equation}
    p_{\mathrm{base}}(t)=p_0\left(1-t/{T_{\max}}\right),
\label{eq:base-prob}
\end{equation}
and the final probability of initiating the proposed skill is
\begin{equation}
    p_{\mathrm{reuse}}(s,t)=p_{\mathrm{base}}(t)I(s).
\label{eq:reuse-prob}
\end{equation}
The decay lets useful skills guide early exploration, while gradually returning control to the learned policy.

Once initiated, the selected skill $\omega_{j^*}$ provides a joint-action sequence $\mathbf{w}_{j^*}^{0:L-1}$, which is executed synchronously by all agents. At internal skill step $\ell$, $w_{j^*,\ell}^{a}$ denotes the action assigned to agent $a$. Because the current state may only approximately match the original initiation state, an assigned action may be unavailable. TSR therefore falls back to the action $u_t^a$ selected by the learned policy whenever necessary:
\begin{equation}
    \tilde u_t^a =
    \begin{cases}
    w_{j^*,\ell}^{a}, & \text{if } w_{j^*,\ell}^{a}\in A_t^a,\\
    u_t^a, & \text{if } w_{j^*,\ell}^{a}\notin A_t^a ,
    \end{cases}
\label{eq:skill-execution}
\end{equation}
where $A_t^a$ is the available action set of agent $a$ at time step $t$. 
%The skill terminates after $L$ steps, after which control returns to the learned policy and another skill may be considered. 
%Through this availability-aware fallback approach, TSR modifies only the behavior used for training-time data collection, leaving the learning objective and decentralized evaluation policy unchanged.
After $L$ steps, the learned policy resumes and TSR may consider another skill. Availability-aware fallback affects only training-time data collection, preserving the learning objective and decentralized evaluation policy.\looseness=-1

\begin{figure*}[t]
\centering
\includegraphics[width=0.96\textwidth]{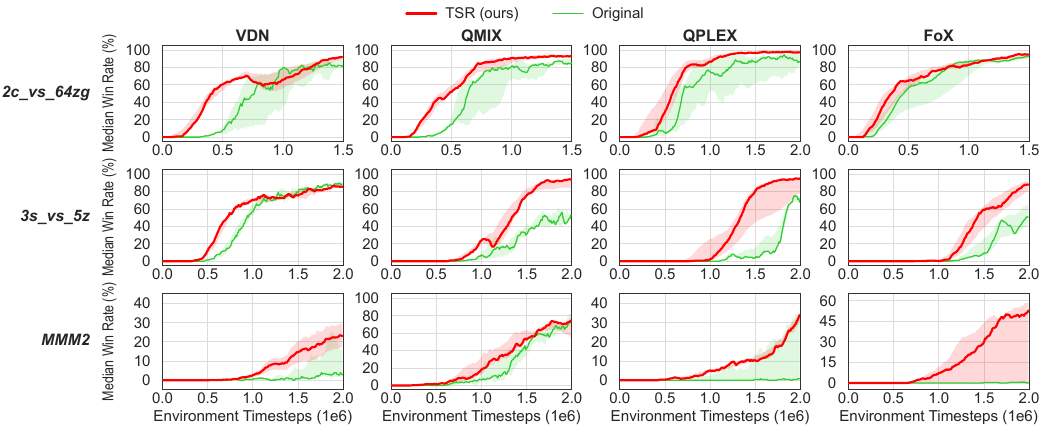}
\vspace{-2mm}
\caption{Generality of TSR across value-decomposition backbones. Each column corresponds to one backbone, and each row corresponds to one SMAC scenario. The red and green curves denote the TSR-enhanced and original variants, respectively.}
\vspace{-5mm}
\label{fig:generality}
\end{figure*}

\section{Experiments}
In this section, we evaluate TSR on cooperative MARL benchmarks against QMIX~\cite{qmix}, CW-QMIX and OW-QMIX~\cite{wqmix}, QPLEX~\cite{Qplex}, RODE~\cite{rode}, RIIT~\cite{riit}, MASER~\cite{jeon2022maser}, and FoX~\cite{fox}.
We further examine its compatibility across MARL backbones, transfer to DQN-based~\cite{DQN} single-agent Atari~\cite{Atari}, and the contributions and training dynamics of its key components.\looseness=-1

\subsection{Benchmarks and Experimental Setup}
The main evaluation is conducted on the StarCraft Multi-Agent Challenge (SMAC)~\cite{smac}, the Multi-Agent
Particle Environment (MPE)~\cite{lowe2017multi}, and Level-Based Foraging (LBF)~\cite{lbf}. 
Specifically, we use \textit{3s\_vs\_5z}, \textit{2c\_vs\_64zg}, \textit{MMM2}, and \textit{3s5z} in SMAC; \textit{10x10-4p-4f} and \textit{8x8-2p-3f} in LBF; and \textit{Adversary} and \textit{Crypto} in MPE. 
We report test win rates on SMAC and episodic returns on MPE and LBF. Unless otherwise specified, all experiments use five random seeds, and learning curves report the median with interquartile ranges. TSR uses QMIX as its default backbone and is enabled only for training-time data collection; it is disabled during evaluation.\looseness=-1
%Further experimental details can be found in the Appendix.
\begin{figure}[t]
\centering
\includegraphics[width=0.96\columnwidth]{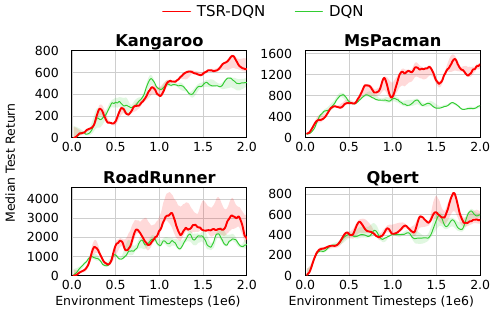}
\vspace{-2mm}
\caption{Single-agent Atari results with DQN. TSR-DQN is the method that applies the same concept of temporal skill reuse to DQN.\looseness=-1 %The curves represent the median evaluation returns, and shaded regions indicate interquartile ranges.
}
\vspace{-3mm}
\label{fig:atari-dqn}
\end{figure}
%%%%%%%%%%%%%%%%%%%%%%%%%%%%%%%%
\begin{figure}[t]
\centering
\includegraphics[width=0.96\columnwidth]{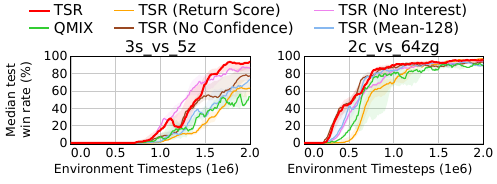}
\vspace{-2mm}
\caption{Ablation study of TSR. \textit{Return Score} uses discounted window return alone. \textit{Mean-128} averages all 128 MMD outputs at each window endpoint instead of the top 8. \textit{No Interest} removes the interest multiplier from the skill-reuse probability. \textit{No Confidence} fixes it at its floor.\looseness=-1}
\vspace{-3mm}
\label{fig:ablation-main}
\end{figure}
%%%%%%%%%%%%%%%%%%%%%%%%%%%%%%%%%
\subsection{Main Results}
As shown in Figure~\ref{fig:main_results}, TSR achieves competitive or superior performance across diverse tasks in SMAC, LBF, and MPE, with particularly pronounced improvements in sample efficiency on several coordination-intensive scenarios.
TSR learns faster and reaches strong final performance on \textit{3s\_vs\_5z}, \textit{2c\_vs\_64zg}, \textit{Crypto}, and both LBF tasks. 
The improvements are especially pronounced on \textit{10x10-4p-4f} and \textit{Crypto}, where TSR substantially outperforms the competing methods. These results suggest that temporal reuse is beneficial when successful behavior depends on sustained coordination rather than isolated actions.
The gains are smaller on \textit{Adversary} and \textit{3s5z}, where several baselines rapidly learn effective policies and leave less room for additional exploration guidance. On \textit{MMM2}, TSR underperforms MASER but outperforms the other baselines. The replay buffer-based subgoal mechanism of MASER may be better suited to the heterogeneous and phase-dependent coordination required by this scenario, whereas fixed joint-action fragments may be less adaptable to rapidly changing combat configurations. However, MASER does not maintain this advantage on \textit{Crypto} or the LBF tasks, suggesting that its relative benefit is less consistent across the evaluated benchmarks. 
On \textit{3s5z}, QPLEX and OW-QMIX learn slightly faster than TSR, but perform substantially worse on the more exploration-intensive \textit{Crypto} and LBF tasks.
Overall, TSR does not rely on a benchmark-specific coordination structure or modify the underlying value-decomposition objective. Instead, it exploits reusable temporal patterns whenever they emerge in online experience, providing substantial improvements when valuable coordinated fragments are difficult to rediscover while remaining competitive when temporal reuse offers limited additional benefit.\looseness=-1
%%%%%%%%%%%%%%%%%%%%%%%%%%%%5
\begin{figure*}[t]
\centering
\includegraphics[width=0.9\textwidth]{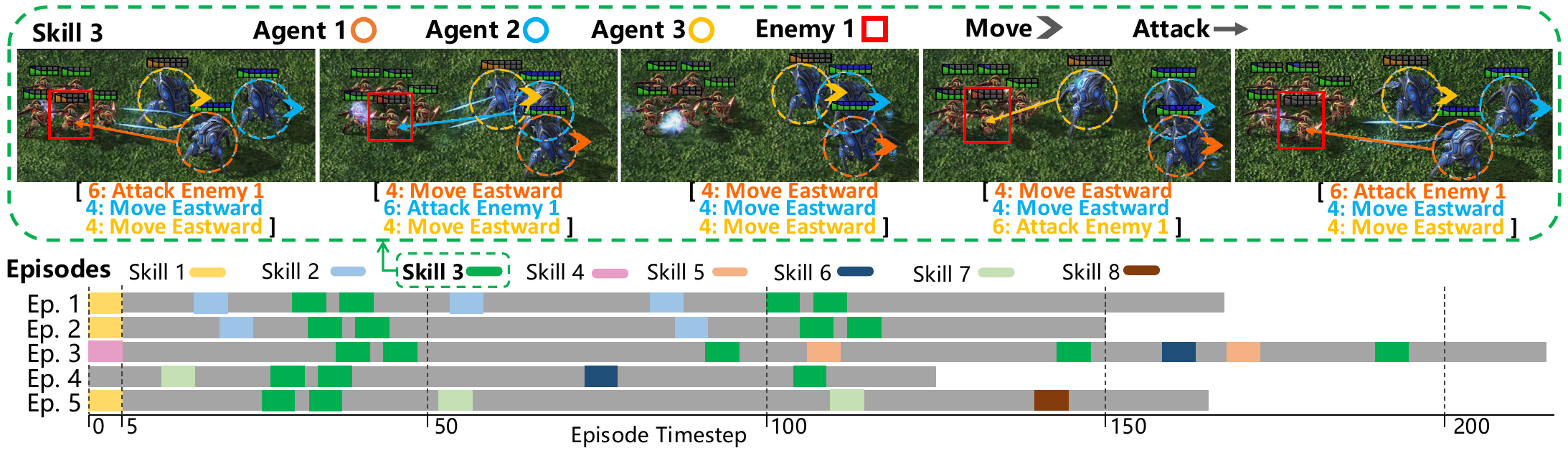}
\vspace{-3mm}
\caption{Visualization of an extracted skill and its reuse during training in \textit{3s\_vs\_5z}. \textbf{Top:} Three Stalkers alternately attack the same enemy while moving eastward, forming a coordinated kiting behavior. \textbf{Bottom:} Execution timelines of five sampled episodes, where colored blocks represent different skills and gray segments denote steps without skill execution.\looseness=-1}
\vspace{-3mm}
\label{fig:visualization}
\end{figure*}
%%%%%%%%%%%%%%%%%%%%%%%%%%%%%%%%%
\subsection{Generality of TSR}
To assess whether TSR depends on a specific MARL backbone, we integrate the same skill discovery, matching, and reuse mechanism into VDN, QMIX, QPLEX, and FoX. As shown in Figure~\ref{fig:generality}, TSR consistently improves the learning efficiency of these methods across the evaluated SMAC scenarios. The gains are particularly pronounced for QPLEX and FoX on \textit{3s\_vs\_5z} and \textit{MMM2}, while TSR-enhanced VDN and QMIX also exhibit faster convergence on several tasks. These results indicate that TSR acts as a modular training-time data-collection mechanism rather than relying on a particular value factorization or exploration strategy.
A single-agent RL problem can be viewed as the special case with one agent, in which joint-action fragments reduce to ordinary action sequences. We therefore apply the same temporal reuse principle to DQN. 
Figure~\ref{fig:atari-dqn} shows that TSR improves the performance of the DQN algorithm, particularly on \textit{MsPacman}.
These results show that the benefit of TSR is not restricted to multi-agent coordination or centralized value decomposition. Reusing high-value temporal fragments can also provide effective exploration guidance in standard single-agent control.\looseness=-1
\subsection{Ablation Study}
%We ablate two key components of TSR, namely MMD-guided skill scoring and interest-aware reuse. 
%\emph{TSR (Return Score)} replaces the score in Eq.~\eqref{eq:skill-score} with the discounted reward accumulated within each fragment, thereby removing the optimistic value-improvement term, while \emph{TSR (No Interest)} removes the state-dependent interest factor and uses only the annealed base reuse probability.
%As shown in Figure~\ref{fig:ablation-main}, the return-score variant outperforms QMIX in some cases but remains consistently below the full model. This supports that high-quality skills should not be selected merely by local reward. The MMD-guided score is more informative because it evaluates whether a fragment moves the agents toward a better future state.
%The no-interest variant also yields weaker and less stable performance. This suggests that selecting the nearest skill alone is insufficient, since an uncertain fragment may still be reused when no stored skill clearly matches the current state. The interest factor mitigates this issue by reducing reuse when state to skill matching is ambiguous. In addition, we conducted ablation studies on other modules and parameters. More details can be found in Appendix~C.
As shown in Figure~\ref{fig:ablation-main}, we conducted ablation studies on the two core mechanisms of TSR: optimistic MMD-based skill scoring and interest-aware skill reuse.
\emph{TSR (Return Score)} replaces Eq.~\eqref{eq:skill-score} with discounted window return alone, while \emph{TSR (Mean-128)} averages all 128 MMD endpoint outputs instead of the top 8, removing optimism. 
\emph{TSR (No Interest)} removes the state-dependent interest multiplier, using only the annealed base reuse probability, whereas \emph{TSR (No Confidence)} fixes the multiplier at its floor.
\emph{TSR (Return Score)} trails even QMIX during early-to-mid training on both maps and reaches a much lower final win rate on \textit{3s\_vs\_5z}, showing that local reward alone favors myopic behavior over transitions toward higher-value future states. 
\emph{TSR (Mean-128)} accelerates learning on \textit{2c\_vs\_64zg} via MMD value estimation, yet lags behind full TSR on \textit{3s\_vs\_5z}, confirming the importance of optimistic top-8 evaluation for identifying promising skills.
Meanwhile, indiscriminate reuse in \emph{TSR (No Interest)} slows early learning on \textit{2c\_vs\_64zg} and caps final performance on \textit{3s\_vs\_5z}, whereas floor-level reuse in \emph{TSR (No Confidence)} avoids early disruption on \textit{2c\_vs\_64zg} but under-utilizes well-matched skills on \textit{3s\_vs\_5z}. 
Combining optimistic scoring with confidence-modulated interest enables full TSR to achieve superior sample efficiency and asymptotic win rates across both tasks.\looseness=-1

\subsection{Visualization}
To illustrate the semantics and reuse patterns of the skills extracted by TSR, Figure~\ref{fig:visualization} displays a representative joint-action fragment and its execution across five episodes on the \textit{3s\_vs\_5z} map. In the upper part of Figure~\ref{fig:visualization}, three Stalkers move eastward while alternately attacking the same enemy, with an intermediate step in which all agents reposition. This coordinated alternation maintains offensive pressure while drawing the enemy forward, forming an interpretable \textbf{kiting skill} that cannot be represented by a single primitive action. 
The lower panel shows five episode trajectories, where colored blocks denote executed skills and green blocks correspond to the skill visualized above. This skill appears in every trajectory and is reused two to five times within an episode, while its execution positions vary and are interleaved with other skills. These patterns indicate that TSR does not bind a skill to a fixed stage of an episode. Instead, it retrieves the same temporally coherent behavior whenever a compatible interaction state recurs. 
Overall, the visualization illustrates that trajectory-derived skills can capture interpretable cooperative tactics and be reused at different stages of an episode.\looseness=-1

\section{Conclusion}
This paper introduced Temporal Skill Reuse (TSR), a training-time framework that extracts high-value joint-action fragments from online experience and reuses them as temporal skills for cooperative MARL. TSR combines optimistic value-based fragment scoring, representation-based state matching, and interest-aware annealed reuse to provide temporary exploration guidance without modifying the backbone learning objective or the decentralized evaluation policy. 
Experiments on SMAC, MPE, and LBF demonstrate that TSR improves sample efficiency and achieves competitive or superior performance across diverse cooperative tasks. Its consistent benefits across multiple MARL backbones and its extension to DQN-based Atari control further indicate that temporal fragment reuse is not tied to a particular value-decomposition architecture or to multi-agent coordination alone. Ablation results also confirm the importance of value-aware fragment selection and state-dependent reuse.
TSR still has certain limitations regarding skill duration and execution methods. 
These settings may limit its flexibility in rapidly changing environments.
Future work will investigate adaptive durations, state-dependent termination, and more flexible execution mechanisms.\looseness=-1

\clearpage
\section*{Acknowledgments}
This work was  supported by the Natural Science Foundation of China (62506210, 62372275, 62502282, 62472261), the foundation of Jinan (JNSX2025004, 202534077), the Key R\&D Program of Shandong Province (2025CXGC010112), Qingdao Key Laboratory of Trustworthy Artificial Intelligence,  Shandong Province Key Laboratory of Network Integration Theory and Technology and Shandong Provincial Laboratory for Humanities and Natural Sciences Collaborative Innovation.
\bibliography{aaai2027}
%%%%%%%%%%%%%%%%%%%%%%%%%%%%%%%%%%%%%%%%%%%%%%%%
%%%%%%%%%%%%%%%%%%%%%%%%%%%%%%%%%%%%%%%%%%%%%%%%
\bigskip
\clearpage
\appendix
\section{APPENDIX}
%%%%%%%%%%%%%%%%%%%%%%%%%%%%%%%%%
\subsection{A. Algorithm of Temporal Skill Reuse}

\begin{algorithm}[h]
\caption{Temporal Skill Reuse during Training}
\label{alg:tsr}
\begin{algorithmic}[1]
\REQUIRE replay buffer \(\mathcal{D}\), skill length \(L\), library size \(K\)

\STATE Initialize skill library \({\cal M}\), \(Z_\phi\), and target network \(Z_{\bar{\phi}}\)

\WHILE{training step \(< T_{\max}\)}
    \STATE Collect trajectory with current policy and TSR reuse
    \STATE Store trajectory into replay buffer \(\mathcal{D}\)
    \STATE Update QMIX with the original TD objective
    \STATE Update \(Z_\phi\) with distributional regression

    \IF{skill update interval is reached}
        \STATE Extract joint-action fragments from \(\mathcal{D}\)
        \STATE Compute skill scores using Eq.~\eqref{eq:skill-score}
        \STATE Keep top-\(K\) skills in \({\cal M}\)
    \ENDIF

    \FOR{each episode step \(t\)}
        \IF{no skill is active}
            \STATE Retrieve \(j^*\) using Eq.~\eqref{eq:match-softmax}
            \STATE Initiate \(j^*\) using Eq.~\eqref{eq:reuse-prob}
        \ENDIF
        \STATE Execute skill action if active, otherwise execute original action
    \ENDFOR
\ENDWHILE
\end{algorithmic}
\end{algorithm}
%%%%%%%%%%%%%%%%%%%%%%%%%%%%%%%%%%%%%%%%%%
\subsection{B. Experimental Details}

\subsubsection{B.1. Hyperparameter Settings}

We evaluate the same TRS algorithm in SMAC, MPE, and LBF. All implementations employ double Q-learning, a QMIX mixing network, experience replay, hard target-network updates, and $\epsilon$-greedy exploration. Skill reuse is enabled only during training and is disabled during decentralized execution. The common training settings and environment-specific skill parameters are summarized in Table~\ref{tab:hyperparameter_settings}.

\begin{table*}[t]
    \centering
    \begin{tabular}{@{}lccc@{}}
\toprule
\textbf{Parameter}                   & \textbf{SMAC}        & \textbf{MPE}         & \textbf{LBF}         \\ \midrule
Learning rate                        & $5\times10^{-4}$     & $5\times10^{-4}$     & $5\times10^{-4}$     \\
Discount factor                      & $0.99$               & $0.99$               & $0.99$               \\
Batch size                           & $32$                 & $32$                 & $32$                 \\
Replay-buffer size                   & $5{,}000$            & $5{,}000$            & $5{,}000$            \\
$\epsilon$ schedule                  & $1.0\rightarrow0.05$ & $1.0\rightarrow0.05$ & $1.0\rightarrow0.05$ \\
$\epsilon$ annealing steps           & $50{,}000$           & $50{,}000$           & $50{,}000$           \\
Target update interval               & $200$ (hard)         & $200$ (hard)         & $200$ (hard)         \\
Gradient clipping norm               & $10$                 & $10$                 & $10$                 \\ \midrule
Skill horizon $L$                    & $5$                  & $2$                  & $3$                  \\
Skill-library capacity $K$           & $20$                 & $10$                 & $20$                 \\
Skill-library update interval        & $200$                & $100$                & $100$                \\
Base skill-reuse probability $p_{0}$ & $0.20$               & $0.20$               & $0.15$               \\
Value-network hidden dimension       & $128$                & $128$                & $128$                \\
MMD particles / top-$n$              & $128/8$              & $128/8$              & $128/8$              \\
Power-kernel exponent $\alpha$       & $2$                  & $2$                  & $2$                  \\
Matching temperature $\tau$          & $1.0$                & $0.5$                & $1.0$                \\
Score weight $\lambda$               & $0.2$                & $0.1$                & $0.2$                \\
Matching-confidence floor            & $0.5$                & $0.7$                & $0.2$                \\ \bottomrule
\end{tabular}
    \caption{Key hyperparameter settings of TSR in the three evaluation environments.}
    \label{tab:hyperparameter_settings}
\end{table*}

\subsubsection{B.2. Hardware and Software Infrastructure}

The experiments were conducted on a computing node equipped with NVIDIA GeForce RTX 3090 GPUs, each with $24\,\mathrm{GB}$ of memory, and two Intel(R) Xeon(R) Gold 6330 CPUs operating at $2.00\,\mathrm{GHz}$. The software environment was based on Ubuntu 22.04.3 LTS. Our implementation used Python 3.8.20 and PyTorch 1.12.1. GPU acceleration was provided by the CUDA 11.3 runtime and cuDNN 8.3.2 included with the PyTorch installation, with NVIDIA driver version 580.76.05.
%%%%%%%%%%%%%%%%%%%%%%%%%
\begin{figure}[t]
\centering
\includegraphics[width=\columnwidth]{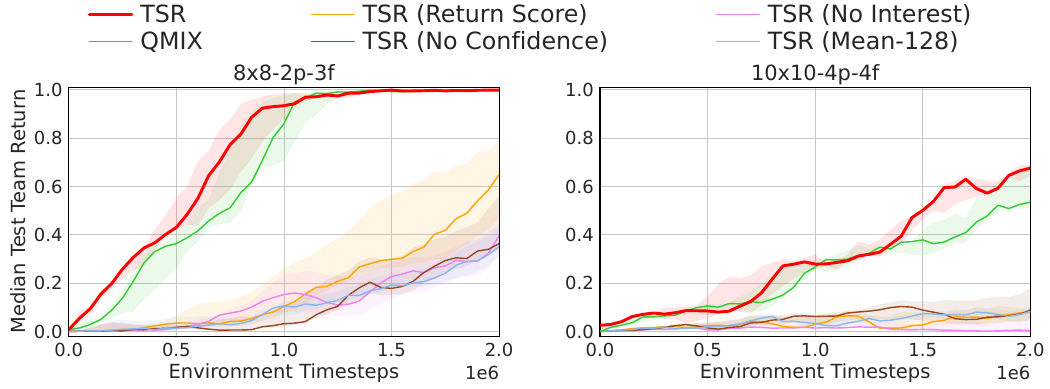}
\caption{Scoring and triggering ablations of TSR on two LBF tasks, \textit{8x8-2p-3f} and \textit{10x10-4p-4f}, using the same variants as Figure~\ref{fig:ablation-main}. TSR (Return Score) uses discounted window return alone, TSR (Mean-128) averages all 128 MMD outputs at each window endpoint instead of the top eight, TSR (No Interest) removes the state-dependent interest multiplier from the skill-reuse probability, and TSR (No Confidence) fixes the multiplier at its floor. The curves report the median test team return, and the shaded regions denote the interquartile range.}
\label{fig:lbf_ablation}
\end{figure}

\begin{figure}[t]
\centering
\includegraphics[width=\columnwidth]{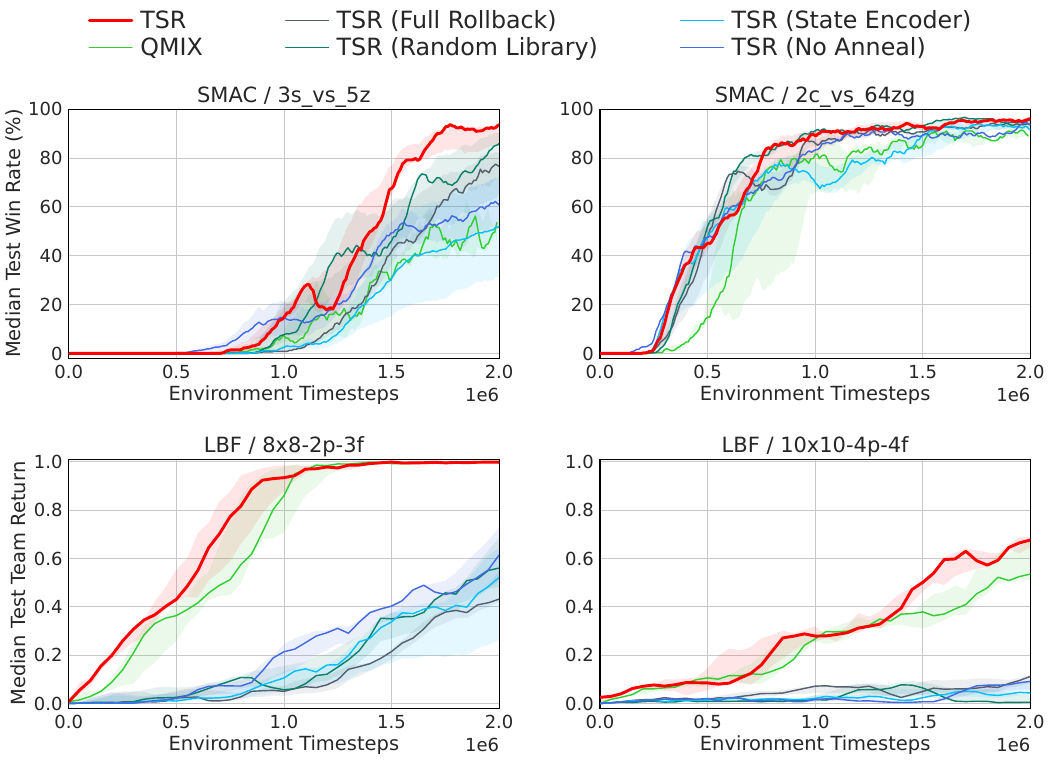}
\caption{Additional pipeline ablations of TSR on two SMAC scenarios, \textit{3s\_vs\_5z} and \textit{2c\_vs\_64zg}, and two LBF tasks, \textit{8x8-2p-3f} and \textit{10x10-4p-4f}. TSR (Full Rollback) terminates the entire joint skill and reverts all agents to the primitive policy upon fallback, TSR (Random Library) populates the library with randomly sampled trajectory fragments, TSR (State Encoder) performs skill matching with a generic state encoder instead of the MMD value representation, and TSR (No Anneal) removes the decay of the base skill-reuse probability. The curves report the median test win rate on SMAC and median test team return on LBF, with shaded regions denoting the interquartile range}
\label{fig:additional_ablation}
\end{figure}
%%%%%%%%%%%%%%%%%%%%%%%%%%%%%%%%%%
\subsection{C. Additional Ablation Studies}
We first extend the scoring and triggering ablations from Figure~\ref{fig:ablation-main} to two sparse-reward LBF tasks, \textit{8x8-2p-3f} and \textit{10x10-4p-4f}, and then examine four further design choices governing how TSR builds, retrieves, and executes skills across both SMAC and LBF. We also evaluate the sensitivity of TSR to the skill length $L$ and skill library size $K$. Together, these experiments provide a comprehensive assessment of how temporal abstraction, value-aware retrieval, and regulated training-time reuse jointly shape cooperative exploration.

\subsubsection{C.1. Extended Component Ablations on SMAC and LBF}
Figure~\ref{fig:lbf_ablation} extends the scoring and triggering ablations from the main text to \textit{8x8-2p-3f} and \textit{10x10-4p-4f}. Full TSR consistently outperforms QMIX across both tasks, accelerating convergence to optimal team return on the smaller grid and establishing a clear advantage in later training stages as task scale and coordination complexity increase. In sharp contrast, removing optimistic value-improvement scoring or confidence-modulated interest degrades performance well below vanilla QMIX on \textit{8x8-2p-3f} and prevents meaningful learning on \textit{10x10-4p-4f}. Whereas dense combat feedback in SMAC allows partially ablated variants to retain moderate exploration benefits, LBF provides sparse rewards under randomized spatial layouts and requires simultaneous loading by cooperating agents. Without optimistic endpoint evaluation, stored fragments fail to prioritize trajectories that guide agents toward rare cooperative states; without calibrated interest gating, mistimed skill execution repeatedly disrupts spatial synchronization.

Figure~\ref{fig:additional_ablation} further evaluates four design choices in how TSR constructs, retrieves, and executes skills across both benchmarks. For library construction and retrieval, TSR (Random Library) populates the library with randomly sampled trajectory fragments rather than high-scoring ones, while TSR (State Encoder) replaces the MMD value representation with a generic state encoder for matching initiation states. For reuse scheduling and execution, TSR (No Anneal) maintains a non-decaying base skill-reuse probability throughout training, whereas TSR (Full Rollback) terminates the entire joint skill and reverts all agents to the primitive policy upon fallback. On \textit{3s\_vs\_5z}, full TSR achieves clear superiority in both sample efficiency and asymptotic win rate. Among these variants, the state-encoder variant suffers the steepest decline, dropping to a level comparable to QMIX with wide variance across runs, which confirms that return-relevant value representations offer a much more informative similarity metric than generic state features. The no-annealing variant gains slight early momentum through persistent reuse but soon stagnates well below full TSR, indicating that stored skills should act as temporary exploration scaffolds rather than continuously overriding a maturing policy. Meanwhile, the random-library and full-rollback variants improve over QMIX under value-aware retrieval and regulated triggering, yet still trail full TSR, verifying the complementary benefits of selective curation and fine-grained execution control. On \textit{2c\_vs\_64zg}, rapid task mastery produces a ceiling effect in final win rates, although the state-encoder variant and QMIX still display slower or less stable intermediate progress than full TSR.

A consistent pattern emerges on the LBF tasks in the bottom row of Figure~\ref{fig:additional_ablation}, where all four additional variants again fall substantially behind QMIX on \textit{8x8-2p-3f} and remain near zero throughout training on \textit{10x10-4p-4f}. Under sparse rewards and strict multi-agent loading constraints, multi-step skill execution becomes highly sensitive to deficiencies anywhere in the pipeline. Populating the library with uninformative fragments, matching states with return-agnostic features, maintaining unannealed intervention, or abruptly aborting joint skills causes agents to repeatedly commit to miscoordinated action sequences that miss narrow reward windows. Taken together, Figures~\ref{fig:lbf_ablation} and~\ref{fig:additional_ablation} demonstrate that while individual simplifications may remain tolerable in forgiving combat scenarios, the full synergy of optimistic scoring, selective storage, value-aware retrieval, and regulated execution is essential for robust exploration across diverse cooperative domains.

\subsubsection{C.2. Sensitivity to Skill Length and Library Size}
\begin{figure}[t]
\centering
\includegraphics[width=\columnwidth]{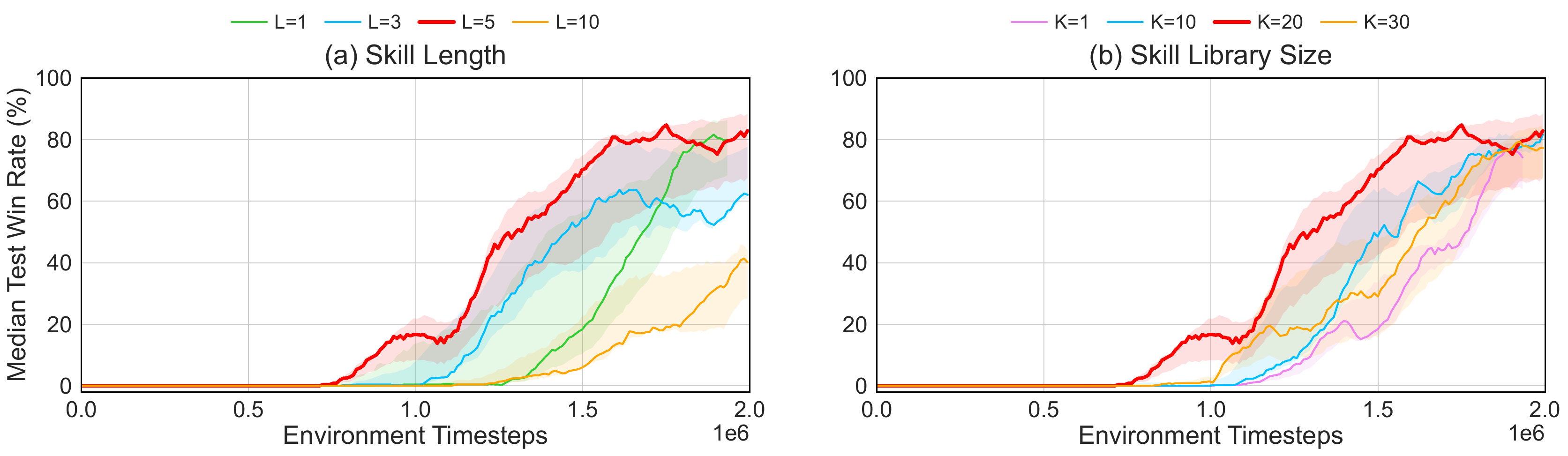}
\caption{Ablation studies of TSR in \textit{3s\_vs\_5z} regarding the parameters \textbf{(a)} skill length $L$ and \textbf{(b)} skill library size $K$.}
\label{fig:parameter_ablation}
\end{figure}

In addition, we conducted experiments on the key parameters of TSR, skill length $L$ and skill library size $K$. As shown in Figure~\ref{fig:parameter_ablation}, $L=5$ provides the fastest convergence and the strongest overall performance. Although $L=1$ eventually reaches a competitive win rate, its improvement occurs considerably later, indicating that very short fragments provide limited temporal abstraction. Conversely, $L=10$ substantially degrades performance. Long action sequences are less flexible under changing interaction states and are more likely to contain actions that become inappropriate as execution progresses. Thus, a moderate skill duration captures meaningful multi-step coordination without excessively constraining the underlying policy.
For the skill library size, $K=20$ achieves the best sample efficiency and maintains consistently strong performance. A small library provides insufficient behavioral diversity and may fail to retain useful coordination patterns for different interaction states. Increasing the library beyond this moderate capacity does not yield further improvement: $K=30$ learns more slowly despite reaching a comparable final win rate. This result suggests that an excessively large library introduces redundant fragments and increases the difficulty of reliable skill retrieval. Therefore, $K=20$ provides a favorable balance between skill diversity and matching complexity.

Taken together with the main-text ablations, these results show that the advantages of TSR do not arise merely from repeatedly executing stored action sequences. Effective temporal reuse requires high-value fragment selection, value-aware state matching, interest-dependent initiation, and a gradually decaying reuse schedule. The parameter study further suggests that moderate temporal and library capacities balance behavioral expressiveness against execution and retrieval complexity. This coordinated design enables TSR to improve exploration efficiency while preserving the original learning objective and fully decentralized execution policy.
%%%%%%%%%%%%%%%%%%%%%%%%%%%
%%%%%%%%%%%%%%%%%%%%%%%%%%%
\subsection{D. Environment Details}
\begin{figure}[t]
\centering
\includegraphics[width=\columnwidth]{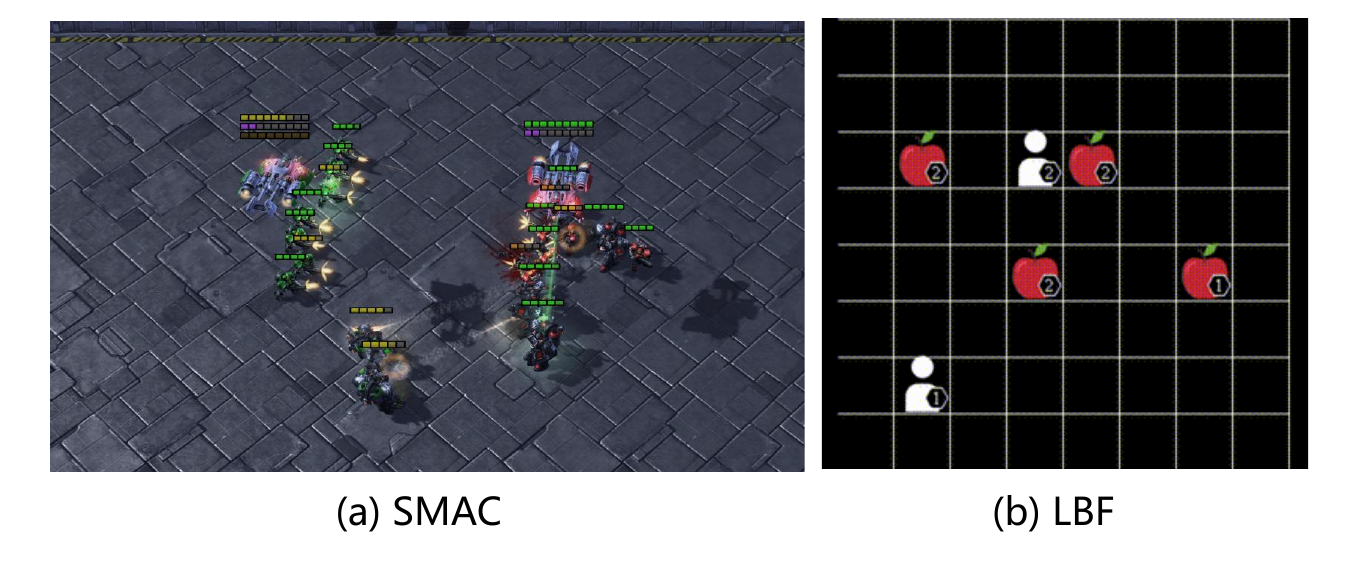}
\caption {Visualization of SMAC and LBF scenarios.}
\label{fig:smac_lbf_map}
\end{figure}
%%%%%%%%%%%%%%%%%%%%%%%%%%%
\begin{table*}[h]
\centering
\begin{tabular}{@{}ccccc@{}}
\toprule
\textbf{Map Name} & \textbf{Ally Units}      & \textbf{Enemy Units}         & \textbf{Type}        & \textbf{Difficulty} \\ \midrule
3s\_vs\_5z        & 3 Stalkers           & 5 Zealots                                                                         & \begin{tabular}[c]{@{}c@{}}micro-trick: \\ kiting\end{tabular}         & Hard                \\
2c\_vs\_64zg      & 2 Colossi            & 64 Zerglings                                                & \begin{tabular}[c]{@{}c@{}}micro-trick: \\ positioning\end{tabular}    & Hard                \\
3s5z              & \begin{tabular}[c]{@{}c@{}}3 Stalkers \& \\ 5 Zealots\end{tabular}                & \begin{tabular}[c]{@{}c@{}}3 Stalkers \& \\ 5 Zealots\end{tabular}                & \begin{tabular}[c]{@{}c@{}}heterogeneous \& \\ symmetric\end{tabular}  & Hard                \\ \midrule
MMM2              & \begin{tabular}[c]{@{}c@{}}1 Medivac, \\ 2 Marauders \\ \& 7 Marines\end{tabular} & \begin{tabular}[c]{@{}c@{}}1 Medivac, \\ 3 Marauders \\ \& 8 Marines\end{tabular} & \begin{tabular}[c]{@{}c@{}}heterogeneous \& \\ asymmetric\end{tabular} & Hard+          \\ \bottomrule
\end{tabular}
\caption{Configuration information for the SMAC scenarios involved in our experiments.}
\label{tab:smac}
\end{table*}

\subsubsection{D.1. StarCraft Multi-Agent Challenge (SMAC)}
SMAC is a cooperative MARL benchmark built on the real-time strategy game StarCraft II and abstracts full gameplay into micromanagement scenarios~\cite{smac}. 
Figure~\ref{fig:smac_lbf_map} (a) shows a screenshot of the SMAC experimental environment.
In each scenario, a team of allied units, each controlled by an individual learning agent, confronts enemy units governed by the built-in game AI. The scenarios vary in unit composition, initial positions, and terrain, requiring coordinated behaviors such as target selection, focus fire, and kiting. Agents select discrete movement and attack actions from local observations, while the global state is available for centralized training. TSR is evaluated on \textit{3s\_vs\_5z}, \textit{2c\_vs\_64zg}, \textit{3s5z}, and \textit{MMM2}, which provide diverse unit compositions and coordination demands for assessing the reuse of high-value joint-action fragments The specific configuration information for each map can be viewed in Table~\ref{tab:smac}.
\subsubsection{D.2. Multi-Agent Particle Environment (MPE)}
\begin{figure}[h]
\centering
\includegraphics[width=\columnwidth]{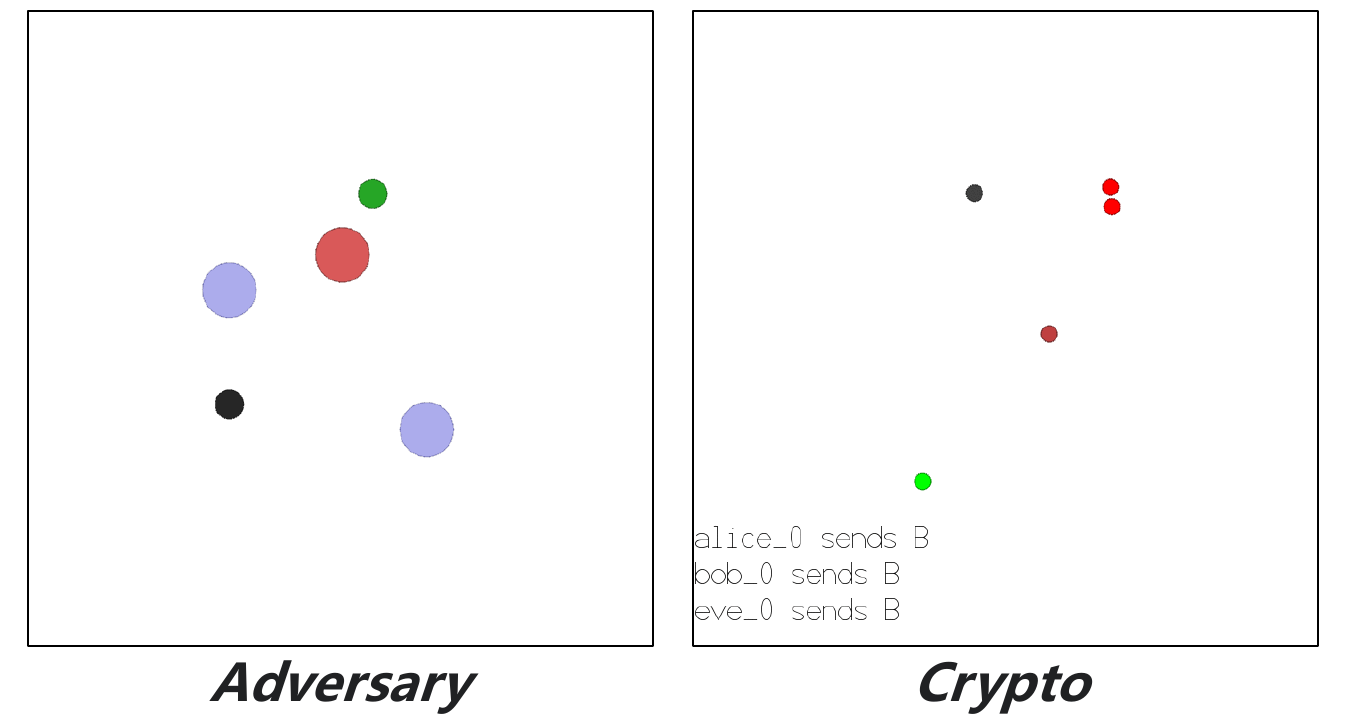}
\caption{Visualization of MPE scenarios.}
\label{fig:mpe_map}
\end{figure}

MPE provides two-dimensional tasks with continuous observations and discrete physical or communication actions~\cite{lowe2017multi}. TSR is evaluated on \textit{Adversary} and \textit{Crypto}, Figure~\ref{fig:mpe_map} shows visualizations of these two scenarios. 

The \textit{Adversary} scenario consists of one adversary (red), three cooperative agents (green) by default, and N landmarks (typically N=2). All agents can observe the positions of the landmarks and other agents. One of the landmarks is designated as the "target landmark" (green). The reward for the cooperative agents depends on the distance of any of them to the target landmark; if the adversary approaches the target landmark, the cooperative agents are penalized. The adversary's reward depends on its distance to the target, but it does not know which landmark is the target. Consequently, the cooperative agents must learn to "spread out" and cover all landmarks to mislead the adversary.

The \textit{Crypto} scenario involves two benign agents (Alice and Bob) and one adversarial agent (Eve). Alice must send a private message to Bob over a public channel. The rewards for Alice and Bob depend on the accuracy with which Bob recovers the message; if Eve succeeds in recovering the message, both agents are penalized (receiving a negative reward). Alice and Bob possess a private key (randomly generated at the start of each round) and must learn to use it to encrypt the message.
\subsubsection{D.3. Level-Based Foraging (LBF)}
%%%%%%%%%%%%%%%%%%%%%%%%%%%
%%%%%%%%%%%%%%%%%%%%%%%%%%%
LBF is a mixed cooperative--competitive grid-world benchmark that emphasizes coordination under sparse rewards~\cite{lbf}. 
Figure~\ref{fig:smac_lbf_map} (b) shows a screenshot of the LBF experimental environment.
Agents and food items are randomly placed on the grid and assigned individual levels. At each step, an agent can move or attempt to load an adjacent food item; collection succeeds only when the summed levels of the agents loading it simultaneously meet or exceed the food level. The resulting reward is assigned only to participating agents and distributed according to their relative level contributions. Agents must therefore balance collecting lower-level food individually against coordinating with suitable partners to obtain higher-level food, while discounting favors rapid collection. Partner selection, synchronized loading, and sparse feedback make the environment challenging for both exploration and credit assignment. TSR is evaluated on \textit{8x8-2p-3f}, denoting an $8\times8$ grid with two agents and three food items, and \textit{10x10-4p-4f}, denoting a $10\times10$ grid with four agents and four food items. These configurations vary the spatial scale, team size, and coordination complexity, providing complementary settings for evaluating temporal skill reuse.

\end{document}